\documentclass[%
 aip, pop,
amsmath,amssymb,
reprint,%
]{revtex4-1}
\usepackage{amscd}
\usepackage{verbatim}
\usepackage{graphicx}
\usepackage{dcolumn}
\usepackage{bm}
\usepackage[T1]{fontenc}
\usepackage{latexsym}
\usepackage{mathptmx}
\usepackage{etoolbox}
\usepackage{dirtytalk}
\usepackage{transparent}
\usepackage{xcolor}
\usepackage{import}
\usepackage{amssymb}
\usepackage{empheq}

\makeatletter
\def\@email#1#2{%
 \endgroup
 \patchcmd{\titleblock@produce}
  {\frontmatter@RRAPformat}
  {\frontmatter@RRAPformat{\produce@RRAP{*#1\href{mailto:#2}{#2}}}\frontmatter@RRAPformat}
  {}{}
}%
\makeatother
\begin{document}

\newcommand{\incfig}[1]{%
    \def\svgwidth{\columnwidth}
\begingroup%
  \makeatletter%
  \providecommand\color[2][]{%
    \errmessage{(Inkscape) Color is used for the text in Inkscape, but the package 'color.sty' is not loaded}%
    \renewcommand\color[2][]{}%
  }%
  \providecommand\transparent[1]{%
    \errmessage{(Inkscape) Transparency is used (non-zero) for the text in Inkscape, but the package 'transparent.sty' is not loaded}%
    \renewcommand\transparent[1]{}%
  }%
  \providecommand\rotatebox[2]{#2}%
  \newcommand*\fsize{\dimexpr\f@size pt\relax}%
  \newcommand*\lineheight[1]{\fontsize{\fsize}{#1\fsize}\selectfont}%
  \ifx\svgwidth\undefined%
    \setlength{\unitlength}{197.26685291bp}%
    \ifx\svgscale\undefined%
      \relax%
    \else%
      \setlength{\unitlength}{\unitlength * \real{\svgscale}}%
    \fi%
  \else%
    \setlength{\unitlength}{\svgwidth}%
  \fi%
  \global\let\svgwidth\undefined%
  \global\let\svgscale\undefined%
  \makeatother%
  \begin{picture}(1,0.89133034)%
    \lineheight{1}%
    \setlength\tabcolsep{0pt}%
    \put(0,0){\includegraphics[width=\unitlength,page=1]{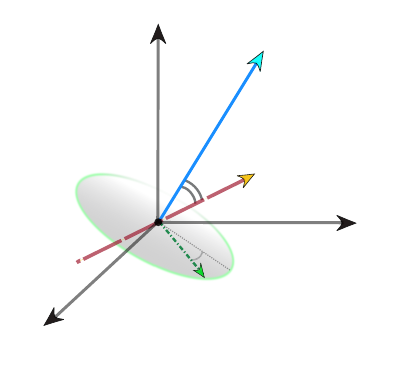}}%
    \put(0.63555057,0.46141543){\color[rgb]{0,0,0}\transparent{0.84815902}\makebox(0,0)[lt]{\lineheight{1}\smash{\begin{tabular}[t]{l}$\textbf{\Huge{u}}$\end{tabular}}}}%
    \put(0.65301329,0.76058044){\color[rgb]{0,0,0}\transparent{0.84815902}\makebox(0,0)[lt]{\lineheight{1}\smash{\begin{tabular}[t]{l}$\textbf{\Huge{v}}$\end{tabular}}}}%
    \put(0.12167731,0.04836638){\color[rgb]{0,0,0}\transparent{0.84815902}\makebox(0,0)[lt]{\lineheight{1}\smash{\begin{tabular}[t]{l}\Huge{$\mathbf{e}_{\alpha}$}\end{tabular}}}}%
    \put(0.48704781,0.15274804){\color[rgb]{0,0,0}\transparent{0.84815902}\makebox(0,0)[lt]{\lineheight{1}\smash{\begin{tabular}[t]{l}\Huge{$\mathbf{k}_{\perp}$}\end{tabular}}}}%
    \put(0.37197354,0.27837897){\color[rgb]{0,0,0}\transparent{0.84815902}\makebox(0,0)[lt]{\lineheight{1}\smash{\begin{tabular}[t]{l}\Large{\textbf{O}}\end{tabular}}}}%
    \put(0.50883876,0.45093482){\color[rgb]{0,0,0}\transparent{0.93108702}\makebox(0,0)[t]{\lineheight{1}\smash{\begin{tabular}[t]{c}\huge{$\theta$}\end{tabular}}}}%
    \put(0.49456201,0.23414465){\color[rgb]{0,0,0}\transparent{0.93108702}\makebox(0,0)[lt]{\lineheight{1}\smash{\begin{tabular}[t]{l}\huge{$\phi$}\end{tabular}}}}%
    \put(0.4023943,0.81952418){\color[rgb]{0,0,0}\transparent{0.84815902}\makebox(0,0)[lt]{\lineheight{1}\smash{\begin{tabular}[t]{l}\Huge{$\mathbf{e}_{\gamma}$}\end{tabular}}}}%
    \put(0.86065447,0.29062337){\color[rgb]{0,0,0}\transparent{0.84815902}\makebox(0,0)[lt]{\lineheight{1}\smash{\begin{tabular}[t]{l}\Huge{$\mathbf{e}_{\beta}$}\end{tabular}}}}%
  \end{picture}%
\endgroup%
    
}

\newcommand{\incfg}[1]{%
    \def\svgwidth{\columnwidth}
\begingroup%
  \makeatletter%
  \providecommand\color[2][]{%
    \errmessage{(Inkscape) Color is used for the text in Inkscape, but the package 'color.sty' is not loaded}%
    \renewcommand\color[2][]{}%
  }%
  \providecommand\transparent[1]{%
    \errmessage{(Inkscape) Transparency is used (non-zero) for the text in Inkscape, but the package 'transparent.sty' is not loaded}%
    \renewcommand\transparent[1]{}%
  }%
  \providecommand\rotatebox[2]{#2}%
  \newcommand*\fsize{\dimexpr\f@size pt\relax}%
  \newcommand*\lineheight[1]{\fontsize{\fsize}{#1\fsize}\selectfont}%
  \ifx\svgwidth\undefined%
    \setlength{\unitlength}{665.84358756bp}%
    \ifx\svgscale\undefined%
      \relax%
    \else%
      \setlength{\unitlength}{\unitlength * \real{\svgscale}}%
    \fi%
  \else%
    \setlength{\unitlength}{\svgwidth}%
  \fi%
  \global\let\svgwidth\undefined%
  \global\let\svgscale\undefined%
  \makeatother%
  \begin{picture}(1,0.48195022)%
    \lineheight{1}%
    \setlength\tabcolsep{0pt}%
    \put(0,0){\includegraphics[width=\unitlength,page=1]{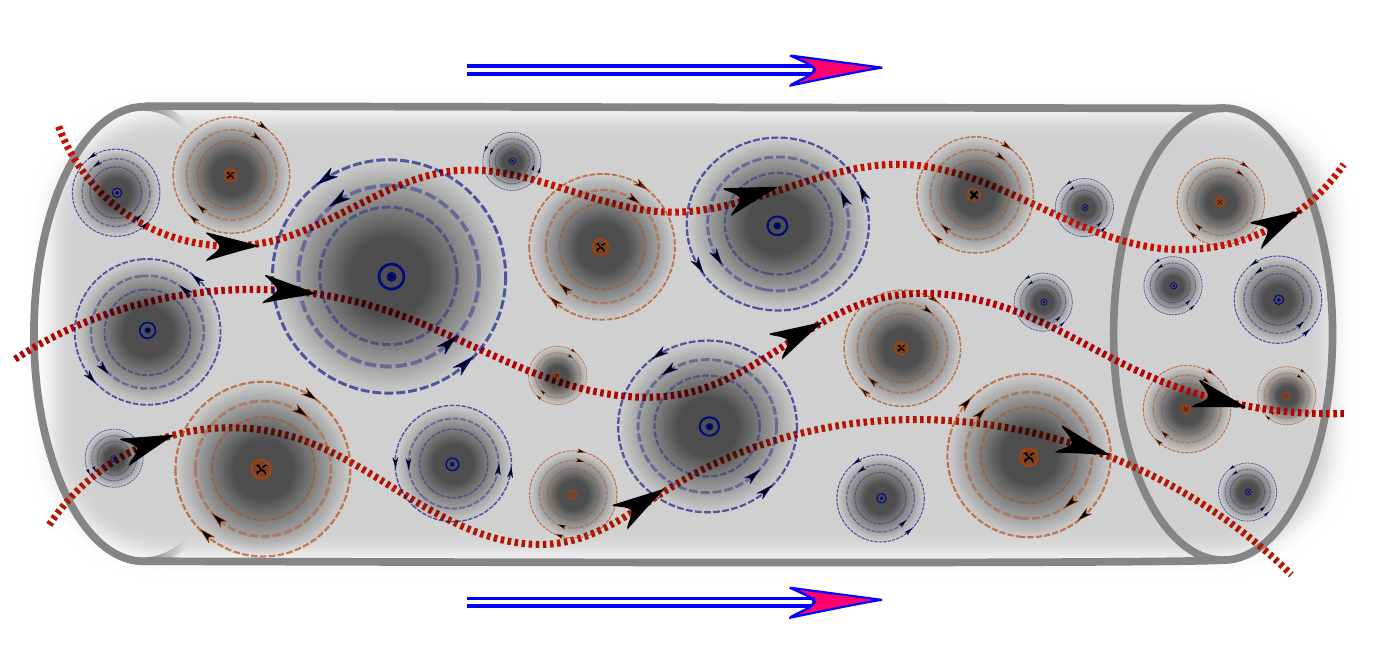}}%
    \put(0.2597597,0.08672616){\color[rgb]{0,0,0}\makebox(0,0)[lt]{\lineheight{1.25}\smash{\begin{tabular}[t]{l}\large{$\mathbf{v}$}\end{tabular}}}}%
    \put(0.76107052,0.36884855){\color[rgb]{0,0,0}\makebox(0,0)[lt]{\lineheight{1.25}\smash{\begin{tabular}[t]{l}$j^{(ext)}$\end{tabular}}}}%
    \put(0.2751485,0.37591505){\color[rgb]{0,0,0}\makebox(0,0)[lt]{\lineheight{1.25}\smash{\begin{tabular}[t]{l}$j^{(ext)}$\end{tabular}}}}%
    \put(0.53157786,0.09195432){\color[rgb]{0,0,0}\makebox(0,0)[lt]{\lineheight{1.25}\smash{\begin{tabular}[t]{l}$j^{(ext)}$\end{tabular}}}}%
    \put(0.84614603,0.23143009){\color[rgb]{0,0,0}\makebox(0,0)[lt]{\lineheight{1.25}\smash{\begin{tabular}[t]{l}$j^{(ext)}$\end{tabular}}}}%
    \put(0.04682914,0.40446922){\color[rgb]{0,0,0}\makebox(0,0)[lt]{\lineheight{1.25}\smash{\begin{tabular}[t]{l}\large{$\mathbf{v}$}\end{tabular}}}}%
    \put(0.00430741,0.06823317){\color[rgb]{0,0,0}\makebox(0,0)[lt]{\lineheight{1.25}\smash{\begin{tabular}[t]{l}\large{$\mathbf{v}$}\end{tabular}}}}%
    \put(0.46255297,0.44942376){\color[rgb]{0,0,0}\makebox(0,0)[lt]{\lineheight{1.25}\smash{\begin{tabular}[t]{l}\Huge{$\mathbf{u}$}\end{tabular}}}}%
    \put(0.46255297,-0.020){\color[rgb]{0,0,0}\makebox(0,0)[lt]{\lineheight{1.25}\smash{\begin{tabular}[t]{l}\Huge{$\mathbf{u}$}\end{tabular}}}}%
    \put(0.97598382,0.37108094){\color[rgb]{0,0,0}\makebox(0,0)[lt]{\lineheight{1.25}\smash{\begin{tabular}[t]{l}\large{$\mathbf{v}$}\end{tabular}}}}%
    \put(0.62701047,0.36978947){\color[rgb]{0,0,0}\makebox(0,0)[lt]{\lineheight{1.25}\smash{\begin{tabular}[t]{l}\large{$\mathbf{v}$}\end{tabular}}}}%
    \put(0.95272085,0.07855561){\color[rgb]{0,0,0}\makebox(0,0)[lt]{\lineheight{1.25}\smash{\begin{tabular}[t]{l}\large{$\mathbf{v}$}\end{tabular}}}}%
    \put(0.25191245,0.30274885){\color[rgb]{0,0.16862745,1}\makebox(0,0)[lt]{\lineheight{1.25}\smash{\begin{tabular}[t]{l}$\delta B$\end{tabular}}}}%
    \put(0.15741168,0.09586306){\color[rgb]{1,0.00392157,0}\makebox(0,0)[lt]{\lineheight{1.25}\smash{\begin{tabular}[t]{l}$\delta B$\end{tabular}}}}%
    \put(0.974,0.15713399){\color[rgb]{0,0,0}\makebox(0,0)[lt]{\lineheight{1.25}\smash{\begin{tabular}[t]{l}\large{$\mathbf{v}$}\end{tabular}}}}%
  \end{picture}%
\endgroup%
   
}

\newcommand{\infg}[1]{%
    \def\svgwidth{\columnwidth}
\begingroup%
  \makeatletter%
  \providecommand\color[2][]{%
    \errmessage{(Inkscape) Color is used for the text in Inkscape, but the package 'color.sty' is not loaded}%
    \renewcommand\color[2][]{}%
  }%
  \providecommand\transparent[1]{%
    \errmessage{(Inkscape) Transparency is used (non-zero) for the text in Inkscape, but the package 'transparent.sty' is not loaded}%
    \renewcommand\transparent[1]{}%
  }%
  \providecommand\rotatebox[2]{#2}%
  \newcommand*\fsize{\dimexpr\f@size pt\relax}%
  \newcommand*\lineheight[1]{\fontsize{\fsize}{#1\fsize}\selectfont}%
  \ifx\svgwidth\undefined%
    \setlength{\unitlength}{273.71997503bp}%
    \ifx\svgscale\undefined%
      \relax%
    \else%
      \setlength{\unitlength}{\unitlength * \real{\svgscale}}%
    \fi%
  \else%
    \setlength{\unitlength}{\svgwidth}%
  \fi%
  \global\let\svgwidth\undefined%
  \global\let\svgscale\undefined%
  \makeatother%
  \begin{picture}(1,0.78579315)%
    \lineheight{1}%
    \setlength\tabcolsep{0pt}%
    \put(0,0){\includegraphics[width=\unitlength,page=1]{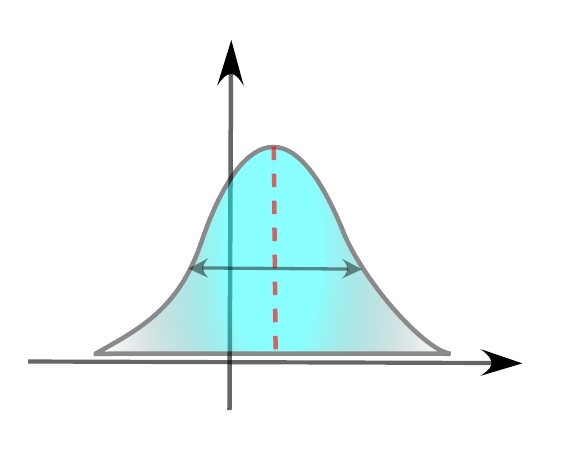}}%
    \put(0.42889562,0.69136107){\color[rgb]{0,0,0}\makebox(0,0)[lt]{\lineheight{1.25}\smash{\begin{tabular}[t]{l}\Huge{$f_{0}(v)$}\end{tabular}}}}%
    \put(0.46664359,0.08553157){\color[rgb]{0,0,0}\makebox(0,0)[lt]{\lineheight{1.25}\smash{\begin{tabular}[t]{l}\Huge{\Huge{$u$}}\end{tabular}}}}%
    \put(0.65511871,0.31113469){\color[rgb]{0,0,0}\makebox(0,0)[lt]{\lineheight{1.25}\smash{\begin{tabular}[t]{l}\Huge{$2v_{T}$}\end{tabular}}}}%
    \put(0.88621026,0.08270622){\color[rgb]{0,0,0}\makebox(0,0)[lt]{\lineheight{1.25}\smash{\begin{tabular}[t]{l}\Huge{$v$}\end{tabular}}}}%
    \put(0.34838355,0.08553157){\color[rgb]{0,0,0}\makebox(0,0)[lt]{\lineheight{1.25}\smash{\begin{tabular}[t]{l}\huge{$\mathbf{0}$}\end{tabular}}}}%
  \end{picture}%
\endgroup%

}


\title[]{Collective effects in a self-consistent anomalous transport of charged particles in plasma with microturbulent magnetic field. I. Weak isotropic turbulence}
\author{Nikolay A. Emelyanov }
  \email{n.emelyanov@ipfran.ru}
  
\affiliation{ 
A.V. Gaponov-Grekhov Institute of Applied Physics of the Russian Academy of Sciences, Ulyanov str. 46, Nizhny Novgorod, 603950 Russia
}
 \affiliation{ 
Pulkovo Astronomical Observatory of the Russian Academy of Sciences, Pulkovo chaussee 65, Saint Petersburg, 196140 Russia
}
\author{Vladimir V. Kocharovsky}

\affiliation{ 
A.V. Gaponov-Grekhov Institute of Applied Physics of the Russian Academy of Sciences, Ulyanov str. 46, Nizhny Novgorod, 603950 Russia
}

\date{\today}
\begin{abstract}
Self-consistent anomalous transport of an ensemble of charged particles in a homogeneous, nonrelativistic, collisionless plasma with a small-scale fixed turbulent magnetic field is analyzed in the framework of the quasilinear kinetic approach through both analytical and numerical methods. General analytical expressions for the velocity-space diffusion tensor components in the Fokker-Planck equation are obtained, taking into account the collective electromagnetic screening of the microturbulent fluctuations, i.e., the anomalous skin effect, in a selected ensemble of particles. In the case of magnetostatic isotropic turbulence, this equation is solved numerically for a thermal charged particle beam driven by an external electric field or decelerating freely due to particle scattering. It is shown that the screening effect can significantly increase the mean free path of the particles in turbulent plasma, thereby limiting its anomalous resistivity, and  produce anisotropy of the particle angular diffusion, resulting in the deviation of an obtained velocity distribution from the Maxwellian one and the appearance of temperature anisotropy. Analytical formulas for the self-consistent mobility of the charged particles and the electrical conductivity of a collisionless plasma beam moving through magnetostatic isotropic turbulence are found. The nonlinear dependence of these anomalous mobility and conductivity on an external electric field is revealed.
\end{abstract}

\maketitle{}

\section{Introduction}
\label{sec1}

Investigation and interpretation of a variety of dynamic phenomena in laboratory and space plasmas usually require determining their kinetic characteristics, such as diffusion coefficients, viscosity, and electrical or thermal conductivity 
\cite{bobrovConductivityDiffusionCoefficients2019,lafleurFrictionStronglyMagnetized2020,joseGeneralizedBoltzmannKinetic2020,  dongCollisionTermUniformly2023a,waybrightEffectsElectronViscosity2024,leeInvestigationResonantLayer2025,numataQuasilinearDissipationEstimates2025}.
However, plasma, especially cosmic plasma, is often noncollisional on scales of interest. The main role in the kinetics of charged particles is played not by their pair collisions, but by their interaction with turbulent fluctuations of electric and magnetic fields \cite{rostokerFluctuationsPlasma1961,chuMagnetostaticModeCrossField1978,Norman1978,karimabadiMagneticReconnectionPresence2013,bianSUPPRESSIONPARALLELTRANSPORT2016,subediChargedParticleDiffusion2017,Khotyaintsev2019,shalchiPerpendicularTransportEnergetic2020,zhangCosmicRayDiffusion2024,islikerTransportParticlesStrongly2025, grahamRoleKineticInstabilities2025}. In this case, the plasma transport coefficients may differ by many orders of magnitude from the "classical" collisional values related to Coulomb scattering and are usually treated as anomalous. 
\par  Research on the transport properties of turbulent plasma is of great importance for solving a number of problems in controlled thermonuclear fusion \cite{rechesterElectronHeatTransport1978,mynickGeneralizedBananadriftTransport1986,robinsonTheoryFastElectron2014,lafleurTransverseForceInduced2019,vogmanParameterizedAnomalousTransport2025}, as well as a wide range of tasks in space plasma physics, such as explaining the formation of high-energy cosmic rays  \cite{toptyginCosmicRaysInterplanetary1985,medvedevGenerationMagneticFields1999,strongCosmicRayPropagationInteractions2007,bellTurbulentAmplificationMagnetic2004,shalchiNonlinearCosmicRay2009,shalchiPerpendicularTransportEnergetic2020,zhangCosmicRayDiffusion2024,Kuhlen2025a,Reichherzer2025} and unveiling the origin of the anomalous resistivity of a high-beta plasma responsible for the evolution of turbulent current sheets in stellar wind, accretion disks, solar active regions, and magnetospheric substorms
\cite{lazarianTurbulenceMagneticReconnection2012, karimabadiMagneticReconnectionPresence2013,bianSUPPRESSIONPARALLELTRANSPORT2016,Khotyaintsev2019,Tummel2020,lazarian3DTurbulentReconnection2020,Cozzani2021,grahamDirectObservationsAnomalous2022,salemPrecisionElectronMeasurements2023,Vicentin_2025,grahamRoleKineticInstabilities2025}.
\par The main focus of this study is often on the particle interaction with electric field fluctuations 
\cite{rostokerFluctuationsPlasma1961,davidsonMethodsNonlinearPlasma1972,Che2017,dongCollisionTermUniformly2023,Yoo2025}. 
Nevertheless, in some cases, the separation of charges in plasma is negligible, or turbulent magnetic fluctuations are excited significantly above the thermal level due to various hydrodynamic and/or kinetic instabilities (see, e.g., Ref.~\onlinecite{bellTurbulentAmplificationMagnetic2004,yoonCollisionalRelaxationBiMaxwellian2016,zhouTurbulentMixingTransition2019,matthaeusTurbulenceSpacePlasmas2021,zhouSpontaneousMagnetizationCollisionless2022,takabeTheoryMagneticTurbulence2023,zhouMagnetogenesisCollisionlessPlasma2024,zhangCosmicRayDiffusion2024}), so that particle scattering in a turbulent magnetic field plays a dominant role. Examples include the interaction of cosmic rays with interplanetary or galactic magnetic fields and the acceleration of particles in collisionless shock waves \cite{toptyginCosmicRaysInterplanetary1985,keenanParticleTransportRadiation2013,subediChargedParticleDiffusion2017,shalchiPerpendicularTransportEnergetic2020,zhangCosmicRayDiffusion2024,Kuhlen2025a}.
\par In these and other cases, however, the study of the scattering process in random fields, which are assumed to be supported by some external sources, is usually limited to the analysis of the motion of individual particles in a vacuum, and the influence of collective effects, including the impact of the self-consistent cooperative fields, is neglected (see., e.g., Ref.~\onlinecite{schlickeiserQuasilinearTheoryCosmic1998,subediChargedParticleDiffusion2017,shalchiPerpendicularTransportEnergetic2020,Kuhlen2025a}). This is acceptable for a rarefied ensemble of charged particles or in the limiting case of a very small average speed of particles compared to their thermal velocity. As will be demonstrated below, for sufficiently dense ensembles (beams) of particles, with an average velocity of the order of thermal velocity or even notably less, a self-consistent approach is needed since the effect of turbulent field screening can be significant. It can produce anisotropy in plasma transport properties, lead to an anomalous resistivity limitation and other nonlinear features, and result in deviations of the ensemble particle-velocity distribution from the Maxwellian one.    
\par This paper presents an analytical and numerical study of the collective anomalous transport of charged particles in a homogeneous, nonrelativistic, collisionless ensemble moving through a microturbulent magnetic field. The analysis is based on the quasilinear kinetic approach, i.e., the first-order perturbation theory [37, 39, 48], with due account for the self-consistent electromagnetic screening, i.e., the anomalous skin effect, assuming that the turbulence is weak and quasi-magnetostatic, and that the ensemble plasma is unmagnetized. 
\par  The task at hand is discussed in its most general form: a selected ensemble or beam of charged particles producing a uniform electric current density interacts with small-scale magnetic turbulence, which causes the diffusion of particles and the relaxation of their average directed momentum in the frame related to the isotropic turbulence. In particular, in the presence of a weak external electric field, an anomalous resistance will appear. In actual cosmic plasma, such an ensemble or beam can be associated with the most movable plasma component, namely, the nonrelativistic electrons, while less movable ions and relativistic electrons or positrons can maintain magnetic fluctuations. This case is preferably assumed below, although our analysis can be applied to other cases as well. 
\par The paper contains the following sections. Section~\ref{sec2} presents the derivation of the Fokker-Planck (FP) equation for an ensemble of particles in turbulent plasma; the corresponding components of the diffusion tensor in velocity space are found in the quasilinear approximation. Section~\ref{sec3} considers the case of a stationary isotropic turbulent magnetic field, when the characteristic screening length and effective angular diffusion coefficient are obtained analytically. Section~\ref{sec4} is devoted to the numerical solution of the resulting FP equation for the problem in the presence of an external electric field and the initial-value problem within the thermal beam of particles. In this section, it is also shown that the screening effect will result in an anisotropy of the stationary velocity distribution of particles and an increase in their mean free path, i.e., the reduction of the anomalous resistivity of the beam plasma. Section~\ref{sec5} consists of conclusions and a discussion of open problems.
\section{Particle diffusion tensor in velocity space}
\label{sec2}
\par Let us consider the propagation of a homogeneous nonrelativistic ensemble (beam) of charged particles, such as electrons, in an isotropic, uniform, collisionless plasma with an excited small-scale turbulent magnetic field, which is maintained by some external currents, for example, currents of charged particles of a different type (ions) or a separate fraction of the same type. In actual conditions of a nonequilibrium cosmic-plasma region, the magnetic turbulence could be supported by the injection of some charged particles, and the beam under consideration could either decay within an initial-value problem or be generated by a transient, relatively weak electric field applied during a finite time period, which is sufficient for the manifestation of anomalous scattering of the beam electrons by magnetic turbulence but is not long enough to destroy this turbulence via strong deformation of the electric currents of other plasma species. 
\par At high beam density, external sources induce significant polarization currents in it, which, in turn, lead to the screening of the turbulent scattering fields. Thus, strictly speaking, the particle transport problem is nonlinear, and the perturbation of an individual particle's trajectory cannot be treated independently, since the value of  the electromagnetic fields must be consistent with the solution of the kinetic equation for the averaged distribution function that determines the dielectric properties of the beam. In other words, the collective influence of all particles on the motion of each particle in the ensemble needs to be taken into account. This problem is similar to that which arises when describing particle scattering in a Coulomb field using the Balescu-Lenard collision integral (see., e.g., Ref.~\onlinecite{lenardBogoliubovsKineticEquation1960,balescuIrreversibleProcessesIonized1960,dongCollisionTermUniformly2023}).   

\par The turbulence is assumed to be sufficiently small-scale and weak, so that when each beam particle scatters, 
the deviation of its direction of motion at a distance of the order of the characteristic correlation length of the magnetic field $\lambda_{cor}$ occurs at a small angle, and the number of magnetized particles is negligible. In other words, we will assume the following conditions: $\beta_{t}:=8\pi P/\bar{B}_{t}^2\gg1$, where $P$ is the beam-plasma gas pressure and $\bar{B}_{t}=\sqrt{\langle B^2 \rangle}$ is the mean square turbulent magnetic field value, and $l_{c}\gg \bar{r}_{g}\gg \lambda_{cor}$, where $l_{c}$ is the mean free path of particles determined by turbulence and $\bar{r}_ {g}$ is their thermal gyroradius. Under these conditions, the change in particle velocities is diffusive in nature and can be described by the FP equation 
\cite{landauCourseTheoreticalPhysics1981,dongCollisionTermUniformly2023a}. 
To find a specific type of coefficients included in this equation, we use the kinetic description via Vlasov-Maxwell equations in a quasilinear approximation 
\cite{davidsonMethodsNonlinearPlasma1972,schlickeiserQuasilinearTheoryCosmic1998,dongCollisionTermUniformly2023} 
and briefly go through the well-known scheme of its derivation.
\par Let us write down the Liouville equation for the velocity distribution function $F(t,\mathbf{r},\mathbf{v})$ of a beam of particles with mass $m$ and charge $q$, moving in random electromagnetic fluctuations defined by the electric and magnetic field vectors,  $\mathbf{E}$ and $\mathbf{B}$ respectively. We assume that the average vectors of these fields are zero: $\langle\mathbf{E}\rangle$, $\langle\mathbf{B}\rangle=0$. The possible value of an external electric field $\mathbf{E}_d$ supporting the particle current, for simplicity, is also considered to be zero in Sections~\ref{sec2}, \ref{sec3}, since it is not required for the derivation of diffusion coefficients. (The presence of a sufficiently weak drive field $\mathbf{E}_d$ leads only to the appearance of an additional term in the equation for the averaged distribution function of electrons, see Section ~\ref{sec4}.) In this case, the Liouville equation is
\begin{align}
    \label{Kinetic_Eq1}
    \frac{\partial F}{\partial t}+\mathbf{v}\cdot \frac{\partial F}{\partial \mathbf{r}} +\frac{q}{m} \left[\mathbf{E}+\frac{1}{c}(\mathbf{v}\times\mathbf{B}) \right] \cdot\frac{\partial F}{\partial \mathbf{v}}=0.
\end{align}
\par Ignoring electrostatic disturbances, in particular, the Langmuir and ion-sound turbulence, we express the vectors of electric field strength and magnetic induction  
\begin{align}
    \label{Field_expressions}
     \mathbf{E}=-\frac{1}{c}\frac{\partial \mathbf{A}}{\partial t},\ \ \ 
     \mathbf{B}=\nabla\times \mathbf{A},
\end{align}
through the vector potential $\mathbf{A}$, which is the solution of the wave equation
\begin{align}
    \label{A_wave_equation}
    \nabla^2\mathbf{A}-\frac{1}{c^2}\frac{\partial}{\partial t}\mathbf{\mathbf{\hat{\varepsilon}_{t}}}\cdot\frac{\partial\mathbf{A}}{\partial t}=-\frac{4\pi}{c}\mathbf{j}^{(ext)}.
\end{align}
Here, $\mathbf{\mathbf{\hat{\varepsilon}_{t}}}$ is the transverse dielectric permittivity integral operator \cite{akhiezerPlasmaElectrodynamics11975}, which takes into account the influence of polarization currents in a homogeneous stationary medium, $\mathbf{j}^{(ext)}$ is the turbulent electric current density of external (to the particles ensemble) sources, and $c$ is the speed of light in a vacuum. In expressions (\ref{Field_expressions}), (\ref{A_wave_equation}) and further, Coulomb calibration of the vector potential, $\nabla\cdot\mathbf{A}=0$, is used.
\par The general kinetic Eq.~(\ref{Kinetic_Eq1}) can be rewritten as follows:
\begin{align}
    \label{Kinetic_eq2}
    \frac{\partial F}{\partial t}+\mathbf{v}\cdot \frac{\partial F}{\partial \mathbf{r}}+ \mathbf{\hat{D}}[\mathbf{A}]\cdot \frac{\partial F}{\partial \mathbf{v}}=0,
\end{align}
where, for the sake of brevity in notation, a linear differential operator $\hat{\mathbf{D}}$ is introduced:
\begin{align}
    \label{Diff_operator}
     \mathbf{\hat{D}}[\mathbf{A}]:=-\frac{q}{mc}\left[\frac{\partial \mathbf{A}}{\partial t}-\mathbf{v}\times(\nabla\times\mathbf{A}) \right].
\end{align}
\par As the turbulence is considered to be weak, the solution of the Eq.~(\ref{Kinetic_Eq1}) can be found with use of the perturbation theory as a series in terms of the small energy of turbulent fluctuations, i.e., $F=f_{0}+f_{1}+...$, where a choice of a required function $f_{0}$ depends on the problem under consideration and is associated usually with a result of averaging over a set of turbulent electromagnetic fields.  
\par Following the standard procedure of a quasilinear theory 
\cite{davidsonMethodsNonlinearPlasma1972,dongCollisionTermUniformly2023}, 
the distribution function $F$ in the specified form should be substituted into Eq.~(\ref{Kinetic_Eq1}). Averaging over the statistical distribution of the value $\mathbf{A}$ (denoted below by angular brackets) and omitting terms of higher order of smallness than the first, one can obtain the following system of quasilinear equations:
\begin{subequations}\label{eq:quasi-linear_system}
    \begin{empheq}[left = \empheqlbrace]{align}
    \label{eq:ql_average_f}
        \dfrac{\partial f_{0}}{\partial t}+\mathbf{v}\cdot \dfrac{\partial f_{0}}{\partial \mathbf{r}} + \left\langle\mathbf{\hat{D}}[\mathbf{A}]\cdot \dfrac{\partial f_{1}}{\partial \mathbf{v}}\right\rangle=0,\\[5pt]
    \label{eq:ql_fluct_f}
        \dfrac{\partial f_{1}}{\partial t}+\mathbf{v}\cdot \dfrac{\partial f_{1}}{\partial \mathbf{r}}+ \mathbf{\hat{D}}[\mathbf{A}] \cdot\dfrac{\partial f_{0}}{\partial \mathbf{v}}=0.
    \end{empheq}
\end{subequations}
\par For solving this system we assume that thermal fluctuations are negligible, and the function $F$ coincides with the state $f_{0}$ at infinite time $t=-\infty$. The Fourier transform of Eq.~(\ref{eq:ql_fluct_f}) for the distribution function perturbation $f_{1}$ leads to the following formal solution as a function of frequency and wave vector (summation over repeated vector and tensor indices is implemented):
\begin{align}
    \label{Sol_pert_kin_eq}
     f_{1}(\omega,\mathbf{k})=-i\hat{D}_{\alpha\beta}\frac{\partial f_{0}}{\partial v_{\alpha}}\frac{A_{\beta}(\omega,\mathbf{k})}{\omega-\mathbf{k}\cdot\mathbf{v}}.
\end{align}
Here, $\hat{D}_{\alpha\beta}$ is the matrix representation of the operator  $\mathbf{\hat{D}}$ in Fourier space, whose components are explicitly written as follows: 
\begin{align}
    \label{Spec_Diff_operator}
    \hat{D}_{\alpha\beta}(\omega,\mathbf{k})=\frac{iq}{mc}\left[(\omega-\mathbf{k}\cdot\mathbf{v})\delta_{\alpha\beta}+k_{\alpha}v_{\beta} \right].
\end{align}
The Fourier transform $\mathbf{A}(\omega,\mathbf{k})$ is the corresponding solution of Eq.~(\ref{A_wave_equation}) in spectral form:
\begin{align}
    \label{solution_wave_eq}
    \mathbf{A}(\omega,\mathbf{k})=\frac{4\pi}{c}\frac{\mathbf{j}^{(ext)}(\omega,\mathbf{k})}{k^2\Lambda(\omega,\mathbf{k})}.
\end{align}
In relation (\ref{solution_wave_eq}), there is a factor $1/\Lambda(\omega,\mathbf{k})$, expressed through the transverse dielectric permittivity of the beam $\varepsilon_{t}(\omega,\mathbf{k})$, which is responsible for the collective effects of the ensemble of particles, in particular, the effect of turbulent field screening \footnote{In the quasilinear approximation, it is assumed that the value of the dielectric permittivity of the beam plasma $\varepsilon_ {t}$ is determined by the undisturbed  particle velocity distribution function $f_{0}$, which imposes restrictions on the applicability of relation (\ref{Sol_pert_kin_eq}). In fact, to use the method described, it is necessary that all characteristic spatial and temporal scales of variation of the function $f_{0}$ be much larger than the corresponding scales of turbulent fluctuations.}:
\begin{align}
    \label{Lambda_factor}
    \Lambda(\omega,\mathbf{k})=1-\frac{\omega^2}{k^2c^2}\varepsilon_{t}(\omega,\mathbf{k}).
\end{align}
In the case where there are no external sources, $\mathbf{j}^{(ext)}=0$, the equality of expression (\ref{Lambda_factor}) to zero defines the dispersion relation for transverse normal waves in the undisturbed medium. However, in the following, we will only be interested in the forced solution, for which $\Lambda(\omega,\mathbf{k})\ne0$, i.e., we will consider nonpropagating fluctuations only 
\par After some simple transformations using the expression found (\ref{Sol_pert_kin_eq}), the equation for the averaged distribution function $f_{0}$ in the system (\ref{eq:quasi-linear_system}) can be rewritten as
\begin{align}
    \label{Fokker_Plank}
    \frac{\partial f_{0}}{\partial t}+\mathbf{v}\cdot \frac{\partial f_{0}}{\partial \mathbf{r}}=\frac{\partial }{\partial v_{\alpha}}\hat{\mu}_{\alpha\beta}\frac{\partial f_{0}}{\partial v_{\beta}}.
\end{align}
This is the form of a FP equation, describing diffusion of particles in velocity space, where the tensor (matrix) of diffusion coefficients is determined by the following formula (the asterisk symbol $^*$ denotes complex conjugation, and the upper index $(ext)$ for the electric current density is omitted here and below): 
\begin{widetext}
\begin{align}    \label{Diffus_coeff_0} 
 \hat{\mu}_{\alpha\beta}=i\left(\frac{4\pi}{c} \right)^2\int\int \frac{\hat{D}_{\alpha\gamma}^{*} \hat{D}_{\beta\gamma_{1}}}{\omega-\mathbf{k}\cdot\mathbf{v}}\frac{\left\langle j_{\gamma}^*(\omega',\mathbf{k}')j_{\gamma_{1}}(\omega,\mathbf{k})\right\rangle}{\Lambda^*(\omega',\mathbf{k}')\Lambda(\omega,\mathbf{k})} \exp{\left[-i(\omega-\omega')t+i(\mathbf{k}-\mathbf{k}')\cdot\mathbf{r}\right]}\frac{d\omega d\omega'd^3k  d^3k'}{k^2k'^2(2\pi)^8}.
\end{align}
\end{widetext}
\par In assumption of stationary and homogeneous turbulence,  the well-known relationship between the correlation function and the spectral density of fluctuations can be used (see, for example, Ref.~\onlinecite{akhiezerPlasmaElectrodynamics21975}):
\begin{align}
    \label{Correlation_func}
    \left\langle j_{\gamma}^*(\omega',\mathbf{k}')j_{\gamma_{1}}(\omega,\mathbf{k})\right\rangle=(2\pi)^4\bar{j}_{\gamma\gamma_{1}}^2(\omega,\mathbf{k})\delta(\omega-\omega')\delta(\mathbf{k}-\mathbf{k}').
\end{align}
Here, $\bar{j}^{2}_{\gamma\gamma_{1}}$ is the tensor of spectral distribution of the external electric current density fluctuations, and $\delta(\cdot)$ is the Dirac function. With use of the relation (\ref{Correlation_func}), one can find the components of the velocity diffusion matrix in the following form:
\begin{align}
    \label{Diffus_coeff}
    \hat{\mu}_{\alpha\beta}=i\left(\frac{4\pi}{c} \right)^2\int \frac{\hat{D}_{\alpha\gamma}^{*} \hat{D}_{\beta\gamma_{1}}}{\omega-\mathbf{k}\cdot\mathbf{v}}\frac{\bar{j}_{\gamma\gamma_{1}}^2(\omega,\mathbf{k})}{|\Lambda(\omega,\mathbf{k})|^2}\frac{d\omega~ d^3k }{(2\pi k)^4}.
\end{align}
\par This formula is the most general expression for the coefficients of the FP equation describing the transport of charged particles in a random electromagnetic field that can be obtained in quasilinear approximation for stationary homogeneous turbulence in the absence of two-particle collisions. Previously, the generalized components of the velocity space diffusion tensor in the FP equation expressed in terms of the electric field fluctuations for the unmagnetized plasmas were also obtained in Ref.~\onlinecite{schlickeiserQuasilinearTheoryGeneral2014}, and their application to the cosmic ray diffusion problem and influence on the effective drag force were considered. Taking into account the restriction of our following analysis in the next sections exclusively by the purely magnetostatic turbulent perturbations limit, only the transverse, i.e. divergence free, component of the electric current density correlation tensor in Eq.~(\ref{Diffus_coeff}) and beneath is remained. Everywhere below, we also assume the distribution of the turbulent electric current fluctuations to be isotropic, i.e. satisfying the following relation\cite{toptyginCosmicRaysInterplanetary1985,shalchiPerpendicularTransportEnergetic2020}:
\begin{align}  
    \label{Isotrop_turb}
    \bar{j}_{\gamma\gamma_{1}}^2(\omega,\mathbf{k})=\frac{1}{2}\bar{j}^2(\omega,k)\left(\delta_{\gamma\gamma_{1}}-\frac{k_{\gamma}k_{\gamma_1}}{k^2}\right),
\end{align}
where $\delta_{\gamma\gamma_{1}}$ denotes the Kronecker symbol, and $\bar{j}^2(\omega,k)$ is a scalar function describing the intensity of these fluctuations.
\par Following the well-known rule\cite{davidsonMethodsNonlinearPlasma1972,dongCollisionTermUniformly2023a} for handling singularities in the denominator of the Fourier transform integrand in expression (\ref{Diffus_coeff}) (the symbol $P$ below denotes integration in the sense of the Cauchy principal value)
\begin{align}
    \label{Landau_pole}
    \lim_{\tilde\gamma\rightarrow0_{+}}~\frac{1}{\omega-\mathbf{k\cdot\mathbf{v}}+i\tilde\gamma}= P\frac{1}{\omega-\mathbf{k\cdot\mathbf{v}}}-i\pi\delta(\omega-\mathbf{k\cdot\mathbf{v}}),
\end{align}
the tensor (\ref{Diffus_coeff}) of particle diffusion coefficients
can be rewritten as follows: 
\begin{widetext}
\begin{align}
    \label{Diffus_tensor}
    \hat{\mu}_{\alpha\beta}=\frac{\pi}{2}\left(\frac{4\pi q}{mc^2} \right)^2\int\left(v^2-v^2_{||}\right) \frac{\bar{j}^2(\omega,k)}{|\Lambda(\omega,k)|^2}\frac{k_{\alpha}k_{\beta}}{k^2}\delta(\omega-\mathbf{k\cdot\mathbf{v}})\frac{ d\omega~ d^3k }{k^2(2\pi)^4},
\end{align}
\end{widetext}
where $v_{||}:=\mathbf{k\cdot\mathbf{v}}/k$ is the particle velocity component along the direction of the turbulent fluctuation wave vector. It is easy to show that for the case of isotropic turbulence the obtained formula (\ref{Diffus_tensor}) can be presented in a more intuitive form \cite{cytovicIntroductionTheoryPlasma1972,akhiezerPlasmaElectrodynamics11975} 
\begin{align}
    \label{Diffus_tensor_struct}
    \hat{\mu}_{\alpha\beta}=\mu_{\perp}\delta_{\alpha\beta}+\left(\mu_{||}-\mu_{\perp}\right)\frac{v_{\alpha}v_{\beta}}{v^2}.
\end{align}
Here, the longitudinal and transverse diffusion coefficients are equal to, respectively,
\begin{widetext}
\begin{align}
    \label{Long_diffus_coeff}
    \mu_{||}(\mathcal{E})=\left(\frac{4\pi q}{mc^2} \right)^2\sqrt{\frac{\mathcal{E}}{2m}}\int_{0}^{+\infty} \int_{0}^{\sqrt{\frac{2\mathcal{E}}{m}}k}\frac{m\omega^2}{2\mathcal{E}k^2}  \left(1-\frac{m\omega^2}{2\mathcal{E}k^2}\right)\frac{\bar{j}^2(\omega,k)}{|\Lambda(\omega,k)|^2}\frac{  d\omega~dk}{k(2\pi)^2},
\end{align}
\begin{align}
    \label{Perp_diffus_coeff}
    \mu_{\perp}(\mathcal{E})=\frac{1}{2}\left(\frac{4\pi q}{mc^2} \right)^2\sqrt{\frac{\mathcal{E}}{2m}}\int_{0}^{+\infty}\int_{0}^{\sqrt{\frac{2\mathcal{E}}{m}}k} \left(1-\frac{m\omega^2}{2\mathcal{E}k^2}\right)^{2}\frac{\bar{j}^2(\omega,k)}{|\Lambda(\omega,k)|^2}\frac{ d\omega~dk }{k(2\pi)^2},
\end{align}
\end{widetext}
where the kinetic energy of the nonrelativistic particles $\mathcal{E}:=mv^2/2$ is introduced.
\par The Eqs.~(\ref{Long_diffus_coeff}) and (\ref{Perp_diffus_coeff}) differ from the standard diffusion coefficients in the theory of particle scattering theory on magnetic turbulence (see, in particular, a cosmic rays diffusion analysis, e.g., Ref.~\onlinecite{toptyginCosmicRaysInterplanetary1985,keenanParticleTransportRadiation2013,schlickeiserCosmicRayTransport2015,shalchiPerpendicularTransportEnergetic2020}) by the presence of an additional integrand factor, $1/|\Lambda|^2$, responsible for the above-mentioned self-consistent screening effect. The peculiarities of the nonrelativistic plasma transport properties arising from this factor are analyzed in the following sections.
\par According to the relation (\ref{Diffus_tensor_struct}), 
the longitudinal coefficient $\mu_{||}$ describes the diffusion of particles by energy values, while the transverse coefficient $\mu_{\perp}$ describes their angular diffusion. Substituting them into Eq.~(\ref{Fokker_Plank}), we obtain a closed equation for the averaged distribution function $f_{0}$ describing the transport of particles in plasma with a microturbulent magnetic field. However, in formulas (\ref{Long_diffus_coeff}) and (\ref{Perp_diffus_coeff}), the spectral density of current fluctuations $\bar{j}^{2}(\omega,k)$ remains undefined and has been considered to be given by external sources. In fact, it must be derived from experimental or numerical data, or model assumptions about the specific shape of the turbulent field spectrum. 
\section{Scattering of particles by magnetostatic perturbations}
\label{sec3}
\subsection{Angular diffusion coefficient. General analytical expressions}
\par If the characteristic pulsation time of the magnetic field $\tau_{B} $ is sufficiently large at the times of interest (i.e., $\tau_B\gg\tau_c$, where $\tau_c$ is the average effective free path time of particles in turbulent plasma without significant changes in their direction or magnitude), then such a field can be considered quasi-stationary and treated as a time-fixed spatial structure \footnote{Consideration of the problem beyond this approximation is of particular interest due to the existence of some evidence of anomalous resistivity appearance in space and laboratory plasmas associated with very low-frequency turbulent electromagnetic waves (see, e.g., Ref.~\onlinecite{jiElectromagneticFluctuationsFast2004, grahamDirectObservationsAnomalous2022}), but it is not provided in this work.}. In a number of works (see, e.g., Ref.~\onlinecite{chuMagnetostaticModeCrossField1978, okudaPlasmaDiffusionDue1979,lazarianTurbulenceMagneticReconnection2012,lazarian3DTurbulentReconnection2020}) based on a simple hydrodynamic approach or numerical computations (see also Ref.~\onlinecite{borodachevDynamicsSelfConsistentMagnetic2017, leThreedimensionalStabilityCurrent2019}), it was shown that such magnetostatic perturbations can exist in plasma for a sufficiently long time and cause strong particle scattering, more significant than the scattering associated with Coulomb collisions, especially if the level of magnetic fluctuations is superthermal. As a result, in magnetoactive plasmas anomalous particle diffusion corresponding to the Bohm-like regime and anomalous electron thermal conductivity across an external uniform magnetic field arise \cite{chuMagnetostaticModeCrossField1978, pavlenkoNonlinearMagneticIslands1981}.
Below, using the results of the kinetic theory presented in the previous section, the angular diffusion coefficient of the FP equation is derived and an estimate is given for the anomalous resistivity of the plasma, determined by the transport of beam particles in a microturbulent magnetic field, under conditions of weak particle magnetization and zero or negligible average magnetic field. 
\par In cases where the spectral distribution of electric current density fluctuations corresponds to magnetostatic disturbances, the following equality holds true:
\begin{align}
    \label{Stat_turb_2}    \bar{j}^2(\omega,k)=2\pi\bar{j}^2_{k}\delta(\omega).
\end{align}
\par Furthermore,  the beam of scattered particles is assumed to have an initial velocity distribution close to Maxwellian and moves relative to stationary turbulent sources at an average velocity $\mathbf{u}$ (therefore, the medium is, strictly speaking, no more isotropic). Then the diffusion tensor components (\ref{Diffus_tensor}) take the form:
\begin{align}
    \label{Diffus_tensor_convect_2}    \hat{\mu}_{\alpha\beta}=\left(\frac{4\pi q}{mc^2} \right)^2\frac{\pi\mathcal{E}}{m}\int \frac{k_{\alpha}k_{\beta}}{k^2}\frac{\bar{j}^2_{k}}{|\Lambda(\mathbf{k\cdot u},k)|^2}\frac{\delta(\mathbf{k}\cdot\mathbf{v})}{k^2}\frac{d^3k  }{(2\pi)^3}.
\end{align}
\par
\begin{figure*}[t]
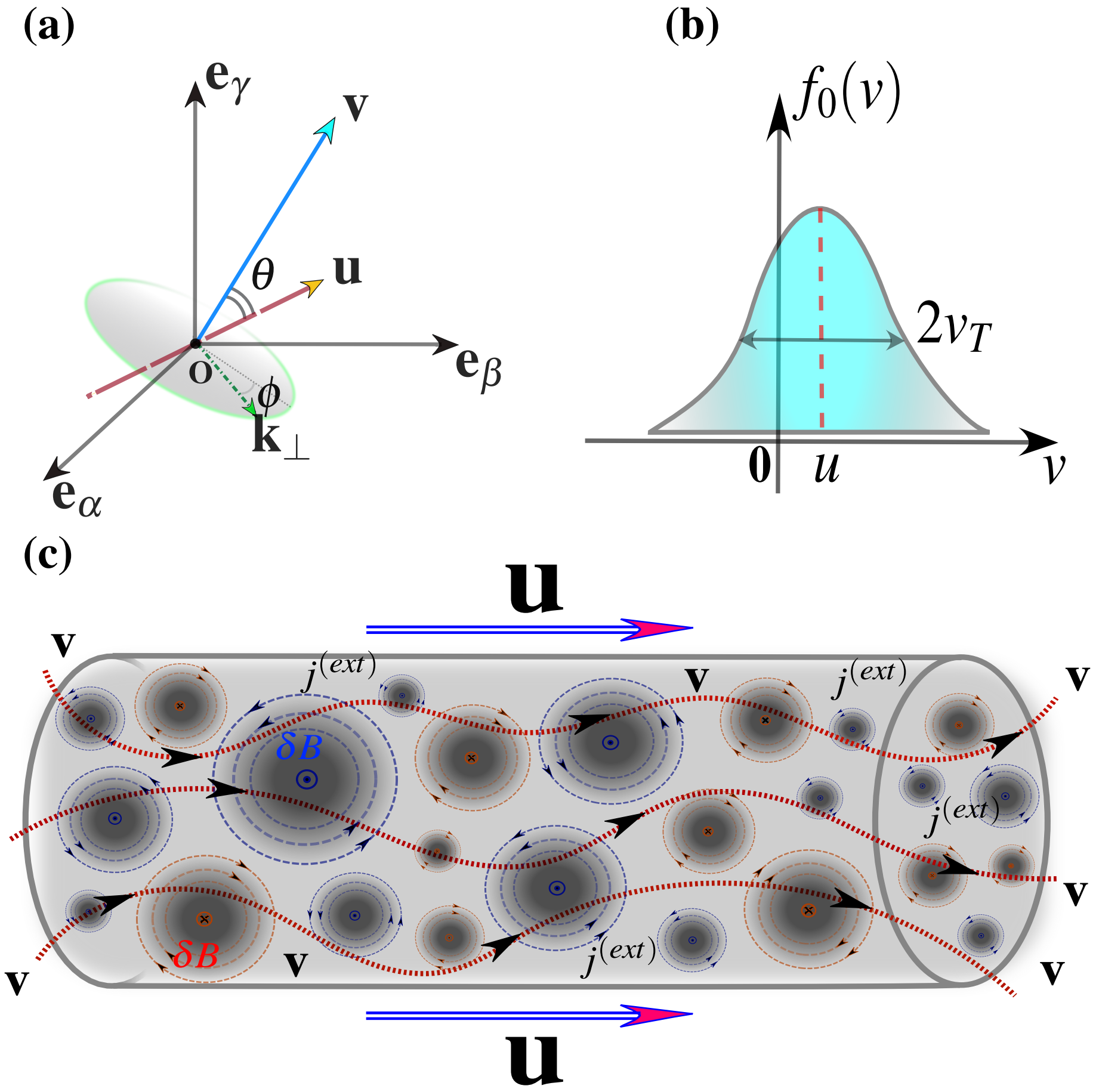
  
\centerline{\Large \bf     
\hspace{0.17 \linewidth}  \color{black}{(a)}
\hspace{0.35 \linewidth}  \color{black}{(b)}
   \hfill}
    \centering

    \resizebox{0.35\linewidth}{0.3\linewidth}{ 
        \incfig{Sketch_Coordinat_system}
    }
    \resizebox{0.35\linewidth}{0.3\linewidth}{
        \infg{Func_distrib_26.09.26}
    }

\centerline{\Large \bf     
\hspace{0.17 \linewidth}  \color{black}{(c)}
   \hfill}
    \resizebox{0.7\linewidth}{0.3\linewidth}{
        \incfg{Turbulence_Scatter_21.09.26}
    }
 
    \caption{ (a) Sketch of a laboratory reference frame, where magnetic-field turbulence is isotropic, with cartesian axes $\mathbf{e}_{\alpha,\beta,\gamma}$ and an azimuthal angle $\theta$ between a single particle velocity $\mathbf{v}$ and the beam drift velocity $\mathbf{u}$.
    The shaded area shows the resonance plane of the wave vectors of the turbulent magnetic field $\mathbf{k}_{\perp}$ that are responsible for the particle (electron) scattering according to Eqs. (25), (26). (b)  Schematic illustration of the averaged velocity distribution function $f_{0} (v)$ of scattered beam particles (electrons).
    The average values of the drift, $u$, and double thermal, $v_{T}$, velocities are marked.
    (c) Two-dimensional illustration of trajectories of the beam particles (electrons) propagation in a background plasma with fixed electric current density, $j^{(ext)}$, of particles (ions) responsible for the microturbulent magnetic field.
    }

    \label{fig:system}
\end{figure*}

 From the expression found (\ref{Diffus_tensor_convect_2}), it can be seen that only magnetic field harmonics with wave vectors that are orthogonal to the direction of particle motion [see Fig.~\ref{fig:system}(a)], and which, for brevity, will be denoted as $\mathbf{k}_{\perp}:=\mathbf{v}\times(\mathbf{k}\times\mathbf{v})/v^2$, contribute to the scattering. When integrating over all directions of wave vectors, it is convenient to count the polar angle from the direction of the particle velocity $\mathbf{v}$, and the azimuthal angle $\phi$ from the direction of the vector $\mathbf{u}_{\perp}:=\mathbf{v}\times(\mathbf{u}\times\mathbf{v})/v^2$ in the orthogonal plane [the plane of resonant wave vectors $\mathbf{k}_{\perp}$ shown in Fig.~\ref{fig:system}(a)]. Thus, we arrive at the following relationship:
\begin{align}
    \label{Diffus_tensor_conv2}    \hat{\mu}_{\alpha\beta}=\frac{1}{2}\left(\frac{4\pi q}{mc^2} \right)^2\sqrt\frac{\mathcal{E}}{2m}\int \frac{k_{\perp\alpha}k_{\perp\beta}}{k^2}\frac{\bar{j}^2_{k}}{|\Lambda(\mathbf{k_{\perp}\cdot u_{\perp}},k)|^2}\frac{dkd\phi}{k(2\pi)^2},
\end{align}
where in the first argument of the $\Lambda$ - function there is a scalar product $\mathbf{k_{\perp}\cdot u_{\perp}}\equiv  ku\cos(\phi)\sin(\theta)$. Here $\theta$ is the angle between the directions of the particle velocity $\mathbf{v}$ and the drift velocity $\mathbf{u}$.

\par Since integration over the variable $\phi$ for an arbitrary function $1/|\Lambda(k,\theta,\phi)|^2$ is not possible, we approximate the corresponding quantity by its mean value (the brackets $\langle\cdot\rangle_{\phi}$ below denote averaging over $\phi$ - angle):
\begin{align}
    \label{Another_aver_Diffus_tensor}    \hat{\mu}_{\alpha\beta}\approx\frac{1}{2}\left(\frac{4\pi q}{mc^2} \right)^2\sqrt\frac{\mathcal{E}}{2m}\int \frac{k_{\perp\alpha}k_{\perp\beta}}{k^2}\left\langle\frac{\bar{j}^2_{k}}{|\Lambda(k,\theta,\phi)|^2}\right\rangle_{\phi}\frac{dkd\phi}{k(2\pi)^2}.
\end{align}
This substitution allows us to eliminate the complex dependence of the integrand on the axial angle $\phi$ and obtain simpler formulas for the diffusion coefficients, expressed as an integral only of the given spectral distribution function of currents. In fact, for the case we are interested in further, the inequality $|\mathrm{Re}\ \varepsilon_{t}|\ll|\mathrm{Im}\ \varepsilon_{t}|$ holds and, therefore, the value $1/|\Lambda|^2$ can only vary between zero and one, so that the above averaging over the azimuthal angle can lead to a difference between the exact value of expression (\ref{Diffus_tensor_conv2}) and the approximate value (\ref{Another_aver_Diffus_tensor}) by only a numerical factor of the order of unit.
\par Finally, the diffusion tensor components (\ref{Another_aver_Diffus_tensor}) of the FP Eq.~(\ref{Fokker_Plank}) can be rewritten in the following form:
\begin{align}               
   \label{Diff_ten_struct_2}    \hat{\mu}_{\alpha\beta}=\mu(\mathcal{E},\theta)\left(\delta_{\alpha\beta}-\frac{{v}_{\alpha}v_{\beta}}{v^2}\right),
\end{align}
\begin{align}               
   \label{Diff_coeff_2}
   \mu(\mathcal{E},\theta)\approx \sqrt\frac{\mathcal{E}}{2m}\left(\frac{4\pi q}{mc^2} \right)^2\int_{0}^{+\infty} \left\langle\frac{\bar{j}^2_{k}}{|\Lambda(k,\theta,\phi)|^2}\right\rangle_{\phi}\frac{dk}{k(8\pi)}.
\end{align}
\par A comparison of the expressions obtained, Eqs.~(\ref{Diffus_tensor_struct}) and (\ref{Diff_ten_struct_2}), shows that for a time-independent magnetic field, the longitudinal coefficient $\mu_{||}$ is zero, which corresponds to the absence of particle diffusion in energy space while preserving their angular diffusion. Thus, as expected, particle scattering in stationary magnetic perturbations is completely elastic.

\subsection{Beam of particles with Maxwellian distribution function}
\par Further simplification of the expression (\ref{Diff_coeff_2}) can only be achieved by assuming a specific form of the undisturbed distribution function of charged particles that determines the dielectric permeability $\varepsilon_{t}$ of their ensemble. The presence of other noncollisional fractions of plasma, which are assumed to be stationary relative to magnetostatic turbulence and support it with their long-lived "external" currents, does not affect the beam self-consistent screening. The screening effect is nonlinear and related to the inhomogeneous magnetic field of the cooperative polarization current of scattered beam particles. For the case of the Maxwellian velocity distribution function of the beam particles, the $\Lambda$~-~function in formula (\ref{Diff_coeff_2}) has the form \cite{akhiezerPlasmaElectrodynamics11975}:
\begin{widetext}
\begin{align}
    \label{Dispersion_eq}
    \Lambda\left(k,\theta,\phi\right)= 1-\frac{(\mathbf{k_{\perp}\cdot u_{\perp}})^2}{k^2c^2}
    \left[1+ 
    i\sqrt{\frac{\pi}{2}}\frac{1}{k^2r_{D}^2}\frac{kv_T}{\mathbf{k_{\perp}\cdot u_{\perp}}}W\left(\frac{\mathbf{k_{\perp}\cdot u_{\perp}}}{\sqrt{2}kv_T}\right)\right].
\end{align}
\end{widetext}
Here, $r_{D}$ is the Debye radius determined by the particles ensemble, $v_{T}=\sqrt{T/m}$ is their thermal velocity, and $W$ is the Faddeeva function (also called Kramp function) \cite{landauCourseTheoreticalPhysics1981}. 
\par When the drift velocity of the ensemble is small compared to the thermal velocity of the particles, i.e. $u\ll v_{T}$ [Fig. \ref{fig:system}(b)], formula (\ref{Dispersion_eq}) can be replaced by its asymptotic expression, where $W\approx1$, and for the absolute value of the  ${\Lambda}$~-~function one can approximately obtain:
\begin{align}
    \label{Dispersion_eq_abs_lowlim}
    |\Lambda( k,\theta,\phi)|^2\approx 1+{\frac{\pi}{2}}\frac{1}{k^4r_{D}^4}\frac{v_T^2}{c^2}\left(\frac{\mathbf{k_{\perp}\cdot u_{\perp}}}{k c}\right)^2.
\end{align}
\par With use of the approximate equality (\ref{Dispersion_eq_abs_lowlim}), averaging over the $\phi$~-~angle in Eq.~(\ref{Diff_coeff_2}) and switching from the spectral distribution of external current density fluctuations $\bar{j}^2_{k}$ to the corresponding spectral distribution of the magnetic field $\bar{B}_{k}^2$, we have the following expression for the angular diffusion coefficient
\begin{align}
    \label{non_aver_dif_coeff}    \mu(\mathcal{E},\theta)\approx\sqrt\frac{\mathcal{E}}{2m}\int_{0}^{+\infty} \frac{q^{2}\bar{B}^2_{k}}{m^2c^2}\frac{k^2}{\sqrt{k^4+\varkappa_{s}^4\sin^2(\theta)}}\frac{kdk}{8\pi},
\end{align}
where the characteristic wavenumber of the screening, determined by the beam plasma frequency of the probe charge ensemble $\omega_{p}$, is introduced:
\begin{align}\label{anomalous_skinlgth}
    \varkappa_{s}=\left(\frac{\pi}{2}\right)^{1/4}\frac{\omega_{p}}{c}\sqrt{\frac{u}{v_T}}.
\end{align}
\par The screening length $l_{s}=1/\varkappa_{s}$ determined in this way also depends on the drift velocity of the directed motion of the particles $u$ and decreases with its growth (this length also arises in the problem of shielding a magnetic dipole moving in plasma \cite{gubchenko1988generation}). The screening effect disappears, i.e. $\varkappa_{s}=0$, in the absence of relative motion between the beam and the sources of the turbulent field. This kind of interaction between the beam particles and magnetostatic fluctuations actually corresponds to the well-known case of electromagnetic field penetration into plasma in the limit of anomalous skin effect \cite{cytovicIntroductionTheoryPlasma1972,landauCourseTheoreticalPhysics1981}. 
\par As can be seen from the formula (\ref{non_aver_dif_coeff}), the obtained diffusion coefficient is anisotropic due to its dependence on the polar angle $\theta$. Nevertheless, in some tasks it is also reasonable to introduce the angle-averaged value
\begin{align}
    \bar\mu(\mathcal{E})=\frac{1}{\pi}\int_{0}^{\pi}\mu(\mathcal{E},\theta)d\theta.
\end{align}
Performing this integration in the Eq.~(\ref{non_aver_dif_coeff}), one can easily obtain the angular diffusion coefficient in the form
\begin{align}
\label{average_din_coefficient}
    \bar\mu(\mathcal{E})=\sqrt\frac{\mathcal{E}}{2m}\int_{0}^{+\infty} \frac{q^2\bar{B}^2_{k}}{m^2c^2}\frac{k^2}{\sqrt{k^4+\varkappa_{s}^4}}\frac{2}{\pi}K\left(\frac{\varkappa_{s}^4}{k^4+\varkappa_{s}^4}\right)\frac{kdk}{8\pi}.
\end{align}
Here, $K$ is a complete elliptic integral of the first kind. From the expression (\ref{average_din_coefficient}), it follows that taking into account the finite length of the screening, i.e. $\varkappa_{s}\ne0$, leads to the appearance of an additional integrand factor, less than unity, which reduces the average value of the angular diffusion coefficient compared to its value for the case of individual particle scattering in magnetic field perturbations in a vacuum. As it will be shown below, this factor also responsible for the limitation of the corresponding anomalous plasma resistivity. 
\subsection{Estimates of angular diffusion coefficient in the case of peaked turbulent spectrum}
\par As it was mentioned above, for the completeness of the charged particle transport task some kind of a priory information about the turbulent spectrum $\bar{B}^2_{k}$ in formulas (\ref{non_aver_dif_coeff}) or (\ref{average_din_coefficient}) is needed. For the sake of definiteness a simple model example will be considered below. 
\par If the spectrum of magnetic fluctuations $\bar{B}^2_{k}$ is a sufficiently localized function of $k$ with a prominent maximum near some value of the wave number $k_{opt}$, such that this dependency can be approximated by the expression
\begin{align}
\label{spectr_B}
    \bar{B}^2_{k}\approx2\pi \bar B_{t}^2\tilde\delta(k-k_{opt}),
\end{align}
where $\tilde\delta(k-k_{opt})$ is the so-called "physical" delta function, which has a small but finite width $\Delta k$ (nevertheless, the turbulent spectrum is assumed to be broad enough for the validity of the quasilinear theory), then the integral expressions (\ref{non_aver_dif_coeff}) and  (\ref{average_din_coefficient}), respectively, can be approximately reduced to simple formulas:
\begin{align}
    \label{main_Mu_formula}
    \mu(\mathcal{E},\theta)\approx \frac{1}{4}\bar\omega_{B}^2\sqrt\frac{\mathcal{E}}{2m} \frac{\lambda_{cor}}{\sqrt{1+\xi^4\sin^2(\theta)}},
     \\
    \label{Mu_formula}
    \bar\mu(\mathcal{E})\approx \frac{1}{4}\bar\omega_{B}^2\sqrt\frac{\mathcal{E}}{2m} \frac{\lambda_{cor}}{\sqrt{1+\xi^4}}\frac{2}{\pi}K\left(\frac{\xi^4}{1+\xi^4}\right).
\end{align}
Here, $\lambda_{cor}$ is the correlation length of magnetic turbulence, defined as $\lambda_{cor}=1/k_{opt}$ (possible inaccuracy in this definition, related to the difference between the actual value of $\lambda_{cor}$ and $1/k_{opt}$, and hence the appearance of the scalar factor of order one in these formulas, is neglected), the dimensionless screening parameter $\xi=\lambda_{cor}\varkappa_{s}$, and the value $\bar{\omega}_ {B}=q\bar{B}_{t}/mc$ is the gyrofrequency of the particles relative to the root mean square value of the turbulent magnetic field $\bar{B}_t$.
\par If the distribution of magnetostatic fluctuations has a large width in the wave vector space with long power tails, i.e. $\bar{B}^2_{k}\sim k^{-\alpha}$, like in Kolmogorov-Obukhov or Lorentz-type turbulence, then the effect of the shielding factor on different spectral components of the field will be different, and more accurate formulas then Eqs.~(\ref{main_Mu_formula}) and (\ref{Mu_formula}) might be needed. According to the relation (\ref{non_aver_dif_coeff}), the effect of screening on the interaction of the particle ensemble with small-scale harmonics, which have short wavelengths, i.e. $k\gg\varkappa_ {s}$, will be insignificant, and the transport of probe charges will be similar to scattering of individual particles on magnetic perturbations. In the opposite limit, $k\ll\varkappa_{s}$, the scattering will be significantly suppressed by the self-consistent screening effect.
\par In the case of a large drift velocity, i.e. $u\gg v_{T}$, the effect of the screening factor on the diffusion coefficient remains qualitatively the same. However, it is not possible to simplify the analytical expression (\ref{Another_aver_Diffus_tensor}), since there is no any asymptotic expansion of the $\Lambda$~-~function in this limit. It can only be stated that for particle propagation angles $\theta$ such that $u\sin(\theta)\ll v_ {T}$, the effect of screening is always small, whereas when the reverse inequality is satisfied, the dispersion expression (\ref{Dispersion_eq}), accurate to terms of the order $u^2/c^2$, is equal to $1+1/(k^2\delta^2)$, where $\delta=c/\omega_{p}$ is the skin layer width. In the latter case, the shielding factor does not depend on the angle $\theta$ and is characterized only by the screening length, which coincides with the skin length.  
\par Thus, based on the expressions (\ref{non_aver_dif_coeff}), (\ref{average_din_coefficient}), (\ref{main_Mu_formula}) and  (\ref{Mu_formula}), we can conclude that the effect of screening on particle transport in the case of magnetostatic turbulence manifests itself in two ways: i) a decrease in the average value of the angular diffusion coefficient [see Eqs.~(\ref{average_din_coefficient}) and (\ref{Mu_formula})] and ii) the emergence of anisotropic particle scattering [see Eqs.~(\ref{non_aver_dif_coeff}) and (\ref{main_Mu_formula})] even for isotropic turbulence and in the absence of average values of electric and magnetic fields, $\langle\mathbf{E}\rangle$ and  $\langle\mathbf{B}\rangle$, which is a consequence of the appearance of the distinguished direction in the system $\hat{\mathbf{e}}_{||}\upuparrows\mathbf{u}$ associated with the motion of the beam as a whole.
\section{Anomalous electrical conductivity of the collisionless plasma with microturbulent magnetic field. Numerical  and analytical estimates}
\label{sec4}

\subsection{Numerical solution of the FP equation for the case of a non-zero drive electric field}
\par As discussed in previous sections, turbulent magnetic field emergence can produce anomalous plasma properties. In particular, if particles scattering on magnetostatic perturbations (e.g. electrons) supported by turbulent currents of another plasma component (e.g. ions) is more significant than direct electron-ion collisions, then anomalous electrical resistivity arises. However, as discussed in Sec.~\ref{sec3}, for a sufficiently dense particle beam, it is important to take into account the screening effect, which modifies the scattering process. The angular diffusion coefficients from the FP equation obtained above, which incorporate these changes, enable us to study the anomalous conductivity of plasma caused by magnetic turbulence.
\par In assumption of the given spectrum of turbulence and negligible reverse action of the scattered probe charges (e.g. electrons) on external sources \footnote{This work does not address the issue of creating a turbulent field and maintaining a constant electric field $\mathbf{E}$
 (as well as the drift velocity $\mathbf{u}$).}, particle transport should obey the obtained FP equation. In this paper, only the case of  small drift velocities, i.e. $u\ll v_{T}$,   homogeneous plasma, $\mathbf{v}\cdot \nabla \equiv 0$,  and the sufficiently narrow (see Sec.~\ref{sec3}) spectral distribution of the magnetic field spatial fluctuations is under consideration. Then, with use of the results of the previous section [the formula (\ref{non_aver_dif_coeff})], Eq.~(\ref{Fokker_Plank}) can be written in the form:
\begin{align}
    \label{Kinetic_equation}
    \frac{\partial f_{0}}{\partial t}+\frac{q}{m}\mathbf{E}_d\cdot\frac{\partial f_{0}}{\partial \mathbf{v}}=\frac{1}{\sin(\theta)}\frac{\partial }{\partial \theta}\frac{D(\mathcal{E})\sin(\theta)}{\sqrt{1+\xi^4\sin^2(\theta)}}\frac{\partial f_{0}}{\partial \theta}.
\end{align}
Here, $\mathbf{E}_d$ is the average electric field that induces stationary electric current and was mentioned in Sec.~\ref{sec2}, and $D(\mathcal{E}):=\bar\omega_ {B}^2\lambda_{cor}\sqrt{m/2\mathcal{E}}/8$ is the absolute value of the angular diffusion coefficient for particles moving in a turbulent small-scale magnetostatic field in the absence of screening. 
\par As clearly seen from Eq.~(\ref{Kinetic_equation}), the collisional term on its right-hand side resembles a simple angular part of the Laplace operator, which is usually occur in a quasilinear theory of particles diffusion in weakly turbulent plasmas (see, e.g., Ref.~\onlinecite{toptyginCosmicRaysInterplanetary1985,shalchiPerpendicularTransportEnergetic2020}), with the  diffusion coefficient, modified by the factor $\sqrt{1+\xi^4\sin^2(\theta)}$. This angular diffusion lead to the isotropisation of the their distribution function and a decrease of the average momentum. The effective diffusion coefficient significantly differs from the case of individual particle scattering when the influence of collective effects lead to the dominance of the screening parameter, i.e. $\xi\gg1$, in the square root factor in the denominator and caused by it angular dependence of the diffusion coefficient. In the approximation under consideration, the angular diffusion coefficient can be compared to a uniaxial ellipsoid in configuration space with the longest axis oriented along the direction of the particle drift velocity $\hat{\mathbf{e}}_{||}$ [see Eqs.~(\ref{main_Mu_formula}) and (\ref{Kinetic_equation})]. The length of this axis, $D(\mathcal{E})$, gives the absolute value of the diffusion coefficient along the current flow direction, and the length of the smallest axis, $D(\mathcal{E})/\sqrt{1+\xi^4}$, determines its transverse value. It should be emphasised that the screening effect actually affects only the transverse component, while the longitudinal value is unchanged. To this respect, the later quantity can be called as an "ordinary" diffusion coefficient, while the former one as an "extraordinary".   
\par The exact analytical solution of the kinetic Eq.~(\ref{Kinetic_equation}) is quite a difficult task (although an approximate analytical solutions quite confirming the following results can be straightforwardly given, it is the subject for a separate work), and therefore only the numerical one is given. The presented results were obtained using standard grid methods for integrating the resulting differential kinetic equation in partial derivatives (see, for example, Ref.~\onlinecite{kahanerNumericalMethodsSoftware1989}). 
\begin{figure}[t]   
    \centering    
    \includegraphics[width=0.45\textwidth]{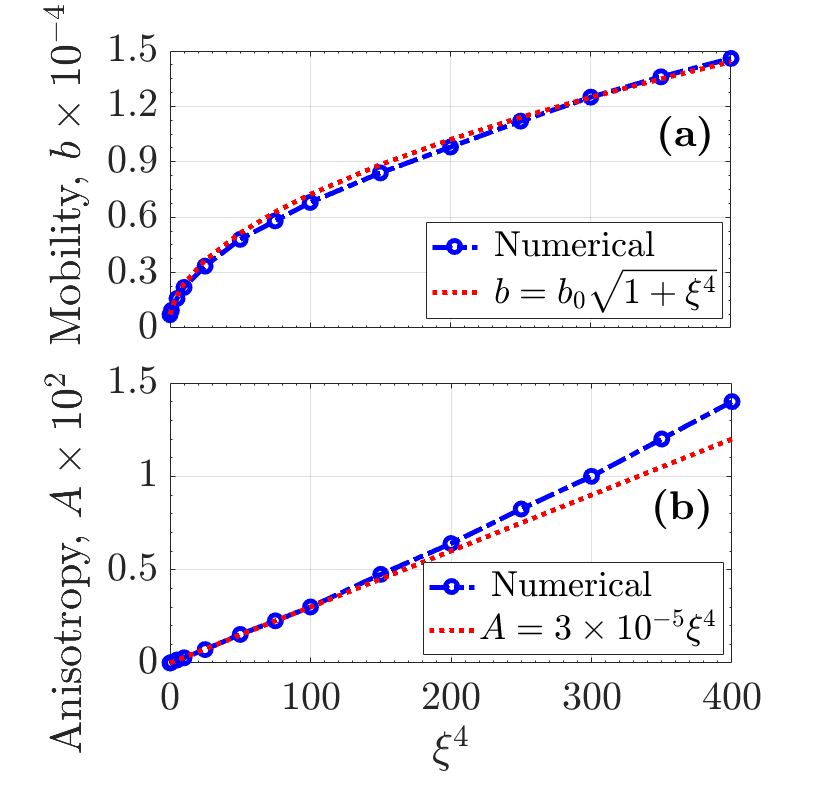}
    
    \caption{Dependence of (a) dimensionless mobility $b=\bar{\omega}_{B}/2\nu_{eff}$ and (b) anisotropy of the particle velocity distribution function $A=1-T_{||}/T_{\perp}$ on the screening parameter $\xi$. Numerical solution - blue dashed-dotted curve, analytical approximation - red dotted curve.}
    \label{fig:Anisotropy}
\end{figure}
\par The numerical solution of the FP equation is found for various values of the screening parameter $\xi$ at a fixed level of turbulent fluctuations, i.e. the value $\bar{\omega}_{B}$, and a given external uniform electric field $\mathbf{E}_d\ne0$, which is not too large in magnitude: $E_d\ll E_{Dr}$, where $E_{Dr}\sim m\bar{\omega}^2_{B}\lambda_{cor}/q$ is the field value that determines the escape threshold of particles in turbulent plasma, similar to the Dreicer field \cite {dreicerElectronIonRunaway1959} for Coulomb collisions. The initial distribution of the probe particles in the form of a Maxwellian function with a mean displacement $u_{0} < v_{T}$ is chosen. Under these conditions, there is a stationary solution for the distribution function $f_0$ with an average velocity $u$, corresponding to the flow of a constant electric current in plasma, the value of which is determined by the magnitude of the electric field and anomalous collisions, i.e. the scattering of particles on turbulent perturbations. 
As a result, finding the ratio of the dimensionless average particle velocity $u/(\sqrt{2}v_{T})$ to the value, also dimensionless, of the applied electric field $(E_d/\bar{B}_{t})\sqrt{2mc^2/T} $, one can obtain the dependence of the effective  mobility of particles in plasma $b(\xi)=\bar{\omega}_{B}/2\nu_{eff}$ on the value of the screening parameter, see Fig.~\ref{fig:Anisotropy}(a) (here $\nu_{eff}=1/\tau_{c}$ is the effective collision frequency in turbulent plasma mentioned above, determined through the naive equality valid in the simplest treatment of stationary conductivity, which in dimensional form can be written as $b_{dim}=q/m\nu_{eff}$).  
\par As expected, strengthening the screening factor leads to an increase in the mean free path of particles $l_{c}$. Thus, the screening leads to the nonlinear dependence of the anomalous mobility and conductivity of beam particles with respect to an external electric field.
According to Fig.~\ref{fig:Anisotropy}(a), the value of their effective mobility is fairly well described by the formula $b=b_{0}\sqrt{1+\xi^4}$ [dashed curve in Fig.~\ref{fig:Anisotropy}(a)], where the value $b_0$ determines the mobility of scattered individual particles in a turbulent magnetic field in the absence of screening. 
Nevertheless, the stationary probe charges velocity distribution function $f_0(\mathbf{v})$, which is the solution to the FP equation, differs from the drifted Maxwellian distribution, as expressed by the appearance of a non-zero anisotropy parameter $A=1-T_{||}/T_{\perp}$, where $T_{||}$ and $T_{\perp}$ are the longitudinal and transverse (to the average momentum) temperatures of the particle ensemble. The dependence of the anisotropy value on the screening parameter $\xi$ is shown in Fig.~\ref{fig:Anisotropy}(b).
\par Thus, even for isotropic turbulence arising in the presence of a distinct direction of mean particle motion, the anisotropy of the diffusion coefficient leads to the appearance of anisotropy in the velocity distribution function, which, when the screening parameter is not too large, increases inversely proportional to the fourth power of the screening length, $\sim l_s^{-4}$ [dashed line in Fig.~\ref{fig:Anisotropy}(b)].
Note that in the absence of additional isotropization factors, i.e., when the anisotropy of the particle distribution is preserved for sufficiently long times, it can become a source of kinetic plasma instabilities, such as Weibel \cite{weibelSpontaneouslyGrowingTransverse1959,hasegawaPlasmaInstabilitiesNonlinear1975, kocharovskyAnalyticalTheorySelfconsistent2016,emelyanovWeibelInstabilityPresence2024} or mirror-type~\cite{hasegawaPlasmaInstabilitiesNonlinear1975,pokhotelovLinearTheoryMirror2002,garyLinTheoryEMI2006} instabilities, which in turn leads to the generation of a small-scale turbulent magnetic field that provides momentum exchange between electrons and ions. In other words, in collisionless plasma in the absence of strong quasi-electrostatic pulsations, it is possible to realise a self-sustaining mode of electric current flow, for which the conductivity is determined by magnetic field fluctuations. This kind of regime can appear under various conditions in laboratory or space plasma, for example, in the central high-$\beta$ regions of current layers during turbulent magnetic reconnection \cite{jiElectromagneticFluctuationsFast2004,karimabadiMagneticReconnectionPresence2013,lazarian3DTurbulentReconnection2020,Cozzani2021,nechaev2025turbulent,Vicentin_2025,grahamRoleKineticInstabilities2025}.   
\par In the case of sufficiently large values of the external electric field, $E_d\sim E_{Dr}$, as with Coulomb collisions, there is no steady-state solution and particles escape, continuously accelerating and gaining energy. Preliminary numerical calculations show that this causes a strong deformation of the distribution function and an increase in anisotropy, $T_{\perp}>T_{||}$. A correct analysis of this regime requires the calculation of the self-consistent change in the distribution function and the screening parameter, which depends on the average beam velocity. In addition, if the directional velocity is comparable in magnitude to the thermal velocity, $u\gtrsim v_{T}$, it is necessary to go beyond the simple approximation considered above and take into account the screening factor determined by the ratio (\ref{Dispersion_eq}) more accurately. Moreover, at sufficiently high relative velocities of different plasma components, instabilities may develop, leading to the generation of other types of turbulence, such as Buneman or ion-acoustic ones, which could play a dominant role, but not considered in this work \cite{cytovicIntroductionTheoryPlasma1972,davidsonMethodsNonlinearPlasma1972,hasegawaPlasmaInstabilitiesNonlinear1975}. 
\begin{figure}[t]   
    \centering
    \includegraphics[width=0.45\textwidth]{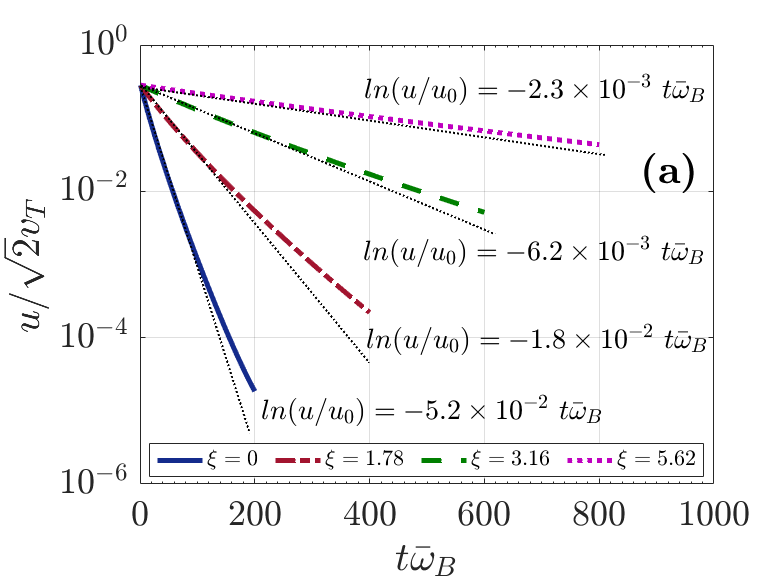}

    \includegraphics[width=0.45\textwidth]{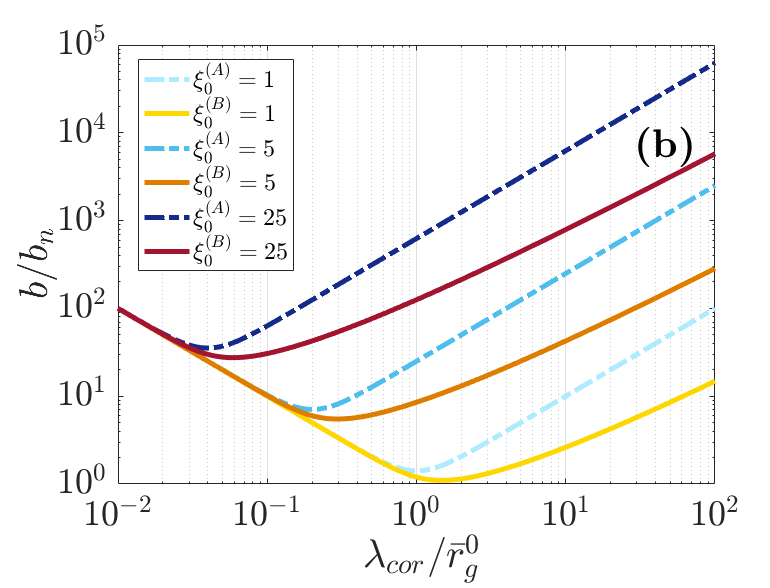}
    
    \caption{(a) Time dependence of the normalized average particle velocity $u$ during free relaxation of its initial value for different values of the screening parameter $\xi$. (b) Dependence of the normalized effective mobility of particles $b/b_{n}$  in turbulent plasma on the dimensionless characteristic scale of magnetic perturbations $\lambda_{cor}/\bar{r}_{g}^{0}$ for different values of screening parameter $\xi_{0}:=(\bar{r}^{0}_{g}/l_{s})^4$.}
    \label{fig:Diffuse_Drift}
\end{figure}
\par It should be noted that for real plasmas, the applicability of the obtained results may be also limited by the finite free path length of particles, which is not related to the magnetic fluctuations under consideration, and by the dimensions of the system or the scale of plasma inhomogeneity.   

\subsection{Free relaxation of the Maxwellian particle beam in a turbulent plasma}
\par  The free path time $\tau_{c}$ of the probe particles in turbulent plasma also can be estimated by the computation of the characteristic decay time of the initial  drift velocity value $u_{0}$, when there is no external average electric field $\mathbf{E}_d$. It should be noted that in this case the application of the analytical formulas obtained in the previous section assumes that the characteristic time of the averaged distribution function $f_0$ change, determined by the effective collision frequency $\nu_{eff}$, is much greater than the characteristic time of magnetic field fluctuations in the particle ensemble reference frame, i.e. $\nu_{eff}\ll k_{opt}u$. This condition imposes restriction on the intensity of magnetic turbulence (or particle rigidity $\rho:=\bar{r}_{g}/\lambda_{cor}$), which is specified below in this section. 
\par Figure~\ref{fig:Diffuse_Drift}(a) shows the numerically determined time dependencies of the normalized drift velocity $u/(\sqrt{2}v_T)$ for different values of the screening parameter $\xi$. The initial sections of the curves in this figure correspond to the stage of exponential decay of currents, and the characteristic decay rate determines the average frequency of the probe particle collisions $\nu_{eff}$, and thus their mobility, determined by the same naive equation $b=\bar{\omega}_{B}/2\nu_{eff}$ as in the previous subsection. However, in the case under consideration, the dependence of the effective mobility of particles on the screening parameter is not described by the simple formula $b=b_{0}\sqrt{1+\xi^4}$ mentioned above. In reality, this dependence corresponds to that given by expression (\ref{Mu_formula}), where a factor with an elliptic integral is additionally taken into account:
\begin{align}
 \label{mobility}
    b=b_{0}\frac{\pi\sqrt{1+\xi^4}}{2 K\left[\xi^4/(1+\xi^4)\right]}.  
\end{align} 
\par According to the obtained results, the determination of the probe charges free path time $\tau_c$ in a plasma with turbulent magnetic field, and therefore the estimation of the effective particles mobility, is not straightforward, and their values can significantly differ for the two methods under consideration (with and without an external electric field $\mathbf{E}_d$). The corresponding dependencies of the  effective mobility normalised by the factor $b_{n}:=b_{0}(\lambda_{cor}/\bar{r}_{g}^{0})$ on the dimensionless characteristic scale of the turbulence $\lambda_{cor}/\bar{r}_{g}^{0}$ (where $\bar{r}_{g}^{0}:=v_{T}/\bar{\omega}_{B}$ denotes the thermal particles gyroradius without the screening effect) for the first and second methods [method (A) and (B), respectively] is presented in Fig.~\ref{fig:Diffuse_Drift}(b).  
\par The discrepancy in the mobility value for the two cases discussed above can be attributed to the different character of the isotropization of particles velocities. Though in the case of the initial drift speed relaxation [method (B)] the distribution velocity functions continuously tends to the angular independent state and therefore particles velocity dynamics can be characterised by the average impact of the diffusion operator, at the presence of the applied external electric field [method (A)] the stationary state of the distribution function and the corresponding effective mobility are determined by the balance of the modified particles angular diffusion in magnetostatic turbulence and the anisotropic drive of the electric filed. In the later case of the angular dependent state the influence of the diffusion coefficient anisotropy on the charges  motion is more direct.  
However, the change in particle mobility due to the screening effect is qualitatively the same in all cases of weak turbulence, and the more precise analytical investigation       of the angular dependency of the stationary velocity distribution function and its impact on the anisotropic particle mobility is the task for a separate work.
\par Now, let us formulate the criteria mentioned above for the applicability of the quasilinear consideration for the task at hand. Taking into account the obtained dependency of the scaling multiplier on the screening parameter $\xi$ for the effective collision frequency $\nu_{eff}$ and hence the mobility in Eq.~(\ref{mobility}), the  condition of slowness of the averaged distribution function dynamics, i.e. $\nu_{eff}\ll k_{opt}u$, can be rewritten as follows:
\begin{align}
\label{eq:QL_condition}
\rho^{2}_{0} :=\left(\frac{\bar{r}_{g}^{0}}{\lambda_{cor}}\right)^2\gg \frac{v_{T}}{u}\frac{K\left[\xi^4/(1+\xi^4)\right]}{\sqrt{1+\xi^4}}.   
\end{align}
\par This formula clearly shows that large values of the screening parameters can significantly weaken restrictions on the quasilinear approach, and such kind of consideration can be provided for a much broader range of characteristics of the magnetic microturbulence.

\subsection{Anomalous plasma electrical conductivity. Analytical estimates}
\par Knowing the corresponding value of the effective mobility (or, equivalently, effective collision frequency $\nu_{eff}$), which is a fundamental characteristics of kinetic properties of the medium, one can easily estimate the anomalous plasma conductivity $\sigma_{eff}$ caused by particle scattering in a turbulent magnetic field. According to the classical Drude - like formula \cite{ashcroftSolidStatePhysics1976}, the following simple relation can be obtained (the possible numerical factor of the order of one in the equation below is omitted): 
\begin{align}
 \label{conductivity}
    \sigma_{eff}=\frac{q^2n}{m\nu_{eff}}=\frac{2q^2n}{m\bar{\omega}_{B}}b \sim      
   {\dfrac{q^2n}{m^{3/2}\bar{\omega}_{B}^{2}}\left(\frac{T}{\lambda_{cor}^{2}}\right)^{1/2}\sqrt{1+\lambda_{cor}^4\varkappa_{s}^4}} .
\end{align}
\par The obtained curve in Fig.~\ref{fig:Diffuse_Drift}(b) corresponding to the first method of the particles mobility estimation explicitly indicate that the turbulent perturbations of different scales make different contributions to anomalous resistivity; i.e., the very small and large magnetic fluctuations do not considerably reduce plasma conductivity, and its minimum (the maximum of the resistivity) is reached at a scale of the order of the screening length $l_s$. In the limit $\lambda_{cor}/\bar{r}_{g}^{0}\ll1$ Fig.~\ref{fig:Diffuse_Drift}(b) clearly shows the growth of the resistivity with the increase of the correlation length (for the fixed energy of particles), which is the result of the decrease in the rigidity factor ($\rho_{0}\sim\lambda_{cor}^{-1}$). Without the screening factor in Eq.~(\ref{conductivity}), conductivity monotonically decreases until the particle rigidity becomes less than unity (actually,   $\rho_{0}^2\lesssim (v_{T}/u)$ for $v_{T}>u$), where the quasilinear approximation is violated, and a fully nonlinear consideration is required. Nevertheless, the screening effect results in the growth of conductivity for the long-wavelength magnetostatic perturbations [see Eq.~(\ref{conductivity}) and  Fig.~\ref{fig:Diffuse_Drift}(b)], which for a large enough value of $\xi$ can be completely described in the quasilinear approximation, and, consequently, put a limit on the plasma anomalous resistivity for a given intensity of magnetic turbulence.      
\par For magnetic fluctuations with a broad spectrum, which can arise, for example, in a turbulent cascade during a nonlinear energy transfer between different spectral components, the screening length determines the characteristic scale, $k^{-1}_{d}\sim l_s$, at which magnetic field fluctuations interact most effectively with electrons, i.e., the scale of turbulence dissipation. However, a detailed study of this phenomenon requires a more consistent description of magnetic turbulence itself, including consideration of the coordinated change in the field and the distribution of particles by energy.  
\par The numerical and analytical results presented above are intended only to illustrate the general patterns of the collective screening effect on the scattering process. They do not take into account a number of important factors that may affect the specific numerical values of the calculated diffusion coefficients and anomalous conductivity values. In particular, they do not address the issue of different types of magnetic turbulence spectrum. More accurate calculations, including those using the particle-in-cell method \cite{borodachevDynamicsSelfConsistentMagnetic2017}, are the subject of a separate study. 
\section{Conclusion}
\label{sec5}
\par This paper examines how the electromagnetic self-consistent screening effect influences anomalous probe particle transport in a nonrelativistic collisionless plasma with a microturbulent magnetic field, that has a zero mean value and satisfies the weak turbulence condition. Using a quasilinear kinetic description, general expressions for the velocity diffusion coefficients of particles that account for this effect are obtained. The case of magnetostatic fluctuations is considered separately, and simple analytical formulas are derived for the relevant coefficients in the FP equation, as well as for the anomalous plasma conductivity caused by particle scattering in a turbulent magnetic field. These formulas explicitly account for the screening effect, demonstrating that it not only decreases the average values of the kinetic diffusion coefficients and limits the anomalous resistivity, but also leads to the emergence of anisotropy in the transport properties of  plasma. This is due to the appearance of the distinguished direction in the medium associated with the average drift velocity of the particle ensemble.  
\par The paper also presents the results of a numerical solution of the FP equation, which describes the angular diffusion of particles propagating in a plasma with a quasi-stationary small-scale turbulent magnetic field. It demonstrates that, in the presence of an external constant electric field, which establishes an average electric current, the stationary distribution function becomes anisotropic one, and the anisotropy parameter increases in inverse proportion to the fourth power of the screening length. 
\par  The results obtained were compared with those previously known for low-density plasma flows, for which the screening effect of magnetic turbulence scattering is negligible. However, important questions remain unanswered, such as providing a self-consistent description of the spectrum of turbulent pulsations and particle dynamics. This would require taking into account changes in the screening length when the distribution function changes and description of the scattered particles reverse effect on external sources that support magnetic field fluctuations. This paper does not consider in detail the case where the turbulent field is nonstationary and particle diffusion by energy is possible. In this case, the screening effect also may be significant, potentially leading to the anisotropic heating and acceleration of particles by turbulent pulsations.  
\par The influence of the screening effect on anomalous probe particle transport in magnetically active plasma with a non-zero mean magnetic field vector is of great interest. Under these conditions, the resonant interaction of turbulent magnetic pulsations with various normal oscillations and waves in the plasma may also be important and should be taken into account. The case of strong turbulence is of particular interest, as there is a significant proportion of magnetized particles in this scenario \cite{islikerTransportParticlesStrongly2025}. Also, generalisation of the problem under discussion to the case of relativistic plasma is necessary, since for relativistic particles their interaction with magnetic field perturbations plays a pivotal role. Further research in this area is desirable.
\begin{acknowledgments}
This work was supported by a Russian Science Foundation grant No 22-12-00308-P.
\end{acknowledgments}
 \section*{Data Availability}
The data that support the findings of this study are available
from the corresponding author upon reasonable request.

\bibliography{biblio}

\end{document}